%% file: block9.tex
\documentclass[11pt,a4paper]{article}
\usepackage[T1]{fontenc}
\usepackage[utf8]{inputenc}
\usepackage{lmodern}
\usepackage{amsmath,amssymb,amsthm,booktabs}
\usepackage[hmargin=29mm,top=27mm,bottom=30mm,footskip=13mm]{geometry}
\usepackage{microtype}
\usepackage{hyperref}
\hypersetup{
  hidelinks,
  pdftitle={An exact T-count of 95 for an AlphaTensor-Quantum benchmark block},
  pdfauthor={Xubin Luo, Cheng Yang},
  pdfsubject={An optimal phase-polynomial implementation of hamming\_15\_high\_block9 with unit charges for T and inverse T.},
  pdfkeywords={quantum circuit optimization, T-count, phase polynomials, AlphaTensor-Quantum, binary symmetric tensor rank, fourth moments},
  bookmarksnumbered=true
}
\ifdefined\pdfinfoomitdate\pdfinfoomitdate=1\fi
\ifdefined\pdfsuppressptexinfo\pdfsuppressptexinfo=15\fi
\ifdefined\pdftrailerid\pdftrailerid{}\fi

\newtheorem{theorem}{Theorem}
\newtheorem{lemma}[theorem]{Lemma}
\newtheorem{corollary}[theorem]{Corollary}
\newcommand{\F}{\mathbb F}
\newcommand{\rk}{\operatorname{rank}}
\newcommand{\im}{\operatorname{im}}
\newcommand{\diag}{\operatorname{diag}}
\newcommand{\block}{\texttt{hamming\_15\_high\_block9}}
\newcommand{\sect}[1]{\par\medskip\noindent\textbf{#1}\enspace}

\title{\Large\bfseries An exact T-count of 95 for an\\
AlphaTensor-Quantum benchmark block}
\author{Xubin Luo, Cheng Yang\\[3pt]
  \small School of Computer Science and Artificial Intelligence,\\
  \small Southwestern University of Finance and Economics, Chengdu, China\\[-1pt]
  \small\strut}
\date{\small 31 December 2026}

\begin{document}
\maketitle
\input{opening}
\input{certificate}
\input{extensions}
\input{fixed}
\input{validation}
\clearpage
\appendix
\input{witness}
\clearpage
\input{appendix}
\clearpage
\input{references}
\end{document}

%% file: opening.tex
\begin{abstract}
The 59-wire block (\block{}) in the AlphaTensor-Quantum benchmark has minimum T-count 95 in the phase-polynomial model. Wang's public decomposition has 97 terms. We count each T gate or its inverse once, with no joint discounts. We allow ancillas initialized to fixed computational-basis states and exclude Hadamard gates and measurements.

We prove that the binary symmetric tensor rank of the cubic signature and the minimum rank of a consistent fourth-moment matrix both equal 95. Local tests over $\mathbb{F}_4$ force vectors into the radical of a residual pairing. A 32-dimensional restriction has minimum length 67. Seven extensions, each increasing the minimum by four, recover the original optimum. Lean verifies both minima and a replacement circuit with identical outputs and phases on all inputs. For one further extension, fixing the old fourth moments of different optimal solutions gives minimum lengths of 99, 100 or 101.
\end{abstract}

\section{The circuit and the cost model}
The benchmark key \block{} selects a single block of a partitioned circuit \cite{data}. The source program applies 151 positive $T$ gates between CNOTs. On the same signature, Ruiz et al.\ report 99 without gadget discounts and 51 with them \cite[Supplementary Table 2]{ruiz}. Wang supplies a 97-row decomposition \cite{wang}. The bounds in \cite[p.~10]{nous} are 85 and 97. The Wave~4 audit gives a lower bound of 86 \cite{omar}.\footnote{The value 95 in that repository for \texttt{block8} concerns a different input.} We identify this block by its full ordered tensor and use undiscounted counts throughout.

A row $y\in\F_2^n$ specifies a parity of the input bits. Its binary symmetric cube has ordered entries $y_i y_j y_k$. Write
\[
 S=\sum_{y\in Y}y^{\otimes3},\qquad
 \tau(S)=\min\{|Y|:Y\text{ represents }S\}.
\]
Lists may include zero and repeated rows. Equal rows cancel in pairs. We keep $S_{iij}=S_{ijj}$ and $S_{iii}$, and call $S$ \emph{pure} when all entries with a repeated index vanish. Evaluating a cubic only on three equal arguments would lose information.

\begin{theorem}\label{main}
For \block{}, $\tau=95$ and the least rank $\rho$ of a consistent binary fourth-moment matrix is also 95. In circuits over $X$, CNOT, $S_{\rm gate}=\diag(1,i)$, $Z=S_{\rm gate}^2$, CZ, $T$ and their inverses, charge one unit for each $T$ or $T^\dagger$ and zero for the other gates. The minimum cost is 95 even with auxiliary bits initialized to fixed computational-basis states and with a global phase allowed. The replacement circuit attains this cost on the original 59 wires and agrees with the source on every output bit and phase for every input.
\end{theorem}

\subsection{From the program to the tensor}
All wire values are affine functions of the input $x$. Write the phase in units of $\pi/4$ as $P(x)\in\mathbb Z/8$ and set $\Delta_i P(x)=P(x+e_i)-P(x)$. For a charged gate on a parity of mask $y$, possibly complemented, the third difference is
\[
                 \Delta_i\Delta_j\Delta_k P(x)=4y_i y_j y_k\pmod{8}.
\]
Indeed each indicated flip of an active bit complements the parity. Successive differences introduce factors $-2$, and the last sign disappears modulo eight. The formula holds even for repeated flips. Every free phase contributes zero, including CZ since its phase modulo eight is four times a binary quadratic. Thus any implementation yields the specified tensor with at most one row per charge.

Conversely a positive parity expands modulo eight with coefficients $1,-2,4$ on its linear, quadratic and cubic submonomials \cite{hc,vandaele}. Matching the signature makes the cubic difference zero, the quadratic differences divisible by four and the linear differences even. Diagonal Clifford gates correct them. Each nonempty parity can be computed on one participating wire and uncomputed, and the source output map is the identity. The explicit program checked below also shares computations between parities.

\sect{Extensions of optimal lists.}
The signature determines which cubic interactions have to survive. A particular shortest list also determines fourth moments that the circuit never specified. Keeping that extra information can exclude every cheapest continuation. We give an input test for one class of signatures, a construction that defeats a test based on pairs of rows, and a criterion for the price of keeping a given fourth-moment matrix.

\sect{Two routes to the lower bound.}
We prove the bound first on a 46-dimensional image (Section~\ref{sec:moment}) and then by isolating a 32-dimensional core (Section~\ref{sec:extensions}). Both proofs use the fact that different pairings share the same fourth moments. We study the cost of retaining those moments in Section~\ref{sec:fixed} and give the numerical tests and formal verification in Sections~\ref{sec:checks} and~\ref{sec:kernel}.

%% file: certificate.tex
\section{Consistency of fourth moments}\label{sec:moment}
Let $d$ be the rank of the flattening $x\mapsto S_x=S(x,\cdot,\cdot)$, $Q_{ij}=S_{iij}$ and $q=\rk Q$. We may restrict to a complement of the kernel of this flattening. Conversely a decomposition on that complement pulls back by projection since $S$ vanishes whenever any argument lies in the kernel. We work in these $d$ coordinates.

Let $z(y)$ list the coordinates $y_i$ and all squarefree products $y_i y_j$, $i<j$. The matrix
\[
 G=\sum_{y\in Y}z(y)z(y)^\top=
 \begin{pmatrix} Q&K\\K^\top&H\end{pmatrix}
\]
has rank at most $|Y|$. A \emph{completion} fixes each entry whose index union has size at most three to the corresponding entry of $S$, using $y_i^2=y_i$. The three pair partitions of a four-set must use the same free binary bit. Write $\rho(S)$ for the minimum rank over these completions. Song, Zheng and Huang give a rank-six fourth table requiring seven rows and minimize over the free bit in dimension four \cite[Theorem~4.1 and Corollary~5.1(i)]{szh}. Restricting to fewer coordinates, or keeping fewer features, gives a lower bound. The Lean statements use all ordered pairs including $(i,i)$ for the linear feature $i$. Duplicating columns and their matching rows does not change rank.

Every consistent completion has a realizing binary list, whose length may exceed its rank. Process the nonempty sets of indices of size at most four in decreasing size. Whenever a moment differs, append the indicator of that set. This flips only the moments indexed by its subsets. Applying a linear change of coordinates to the resulting list shows that it preserves consistency. This also justifies passing to effective coordinates for $\rho$.

\begin{lemma}\label{rank}
Let $J$ invert a nonsingular principal block of $Q$ of order $q$, padded by zeros. Set
\[
 L=\{\lambda:K\lambda\in\im Q\},\qquad
 R=(H+K^\top JK)|_{L\times L}.
\]
Then $\rk G=2\rk[Q\ K]-q+\rk R$. With all features, $\rk[Q\ K]=d$.
\end{lemma}
\begin{proof}
Standard basis vectors spanning the quotient by the radical give the principal block, so $QJQ=Q$. Eliminate that block by congruence. The remaining linear block is zero and its cross block has rank $s=\rk[Q\ K]-q$ and kernel $L$. Choose coordinates making the nonzero cross block an identity of order $s$. The corresponding $2s$-block has the form $\left(\begin{smallmatrix}0&I\\ I&D\end{smallmatrix}\right)$. Its inverse has lower right block zero, so eliminating it leaves $R$ unchanged. The first block row with all features is the flattening with duplicate columns removed.
\end{proof}

For a free lower right block, Fulek and Kyn\v{c}l give the minimum rank \cite[Lemma~14]{fulek}. Dougherty, Mauldin and Tiefenbruck use quadratic multipliers and fourth-order consistency for the cocubic covering problem \cite[Definition~5.1 and Theorem~5.2]{dmt}. For pure cubics Khoruzhii \cite[Sec.~2, Eqs.~(3)--(4)]{khor} identifies the maximum certificate level with half the minimum rank of a restricted pairing. His local bound adds twice the rank of the radical's external pairing to the internal rank. He branches on kernel vectors. The \texttt{FTQCLean} project formalizes a pure quartic obstruction and its notes discuss higher residual ranks \cite{ftqc}. Beiersdorf et al.\ use mixed affine constraints and corrections \cite[Secs.~10--11]{beiers}.

Squaring a shared linear factor over an extension field already removes fourth-order terms in \cite[Lemma~6.2, Eq.~(6.4)]{obozov}. Here $Q$ has rank seven. After eliminating its nonsingular block we use the mixed pairing to force a particular kernel direction in each local test over $\F_4$. One binary sum of pairings of these vectors cancels every free fourth moment. It rules out all completions of rank below 95 at once.

\sect{Two related questions.}
In \cite[Theorems~1, 7 and 8]{recovery} the table through degree $2m$, including the constant, is \emph{given}. Here we omit the constant and minimize over the fourth moments. For the pure $K_4$ example of \cite[Sec.~5]{cocubic}, this minimum is 30, the shortest list has 33 rows and imposing even length raises the cost to 34. For the present block a list attains the minimum rank.

\subsection{A local obstruction}
Take the 46 directions encoded in the certificate, in the order of its 29 basis directions, 14 removed directions and three remaining directions. The restricted flattening has rank 46. For $K_0$ use the 406 pairs on the first 29 directions. Direct elimination gives
\[
 q=7,\qquad \rk[Q\ K_0]=32,\qquad
 \dim L_0=406-(32-7)=381.
\]
Here $L_0$ is the admissible space of Lemma~\ref{rank} for $K_0$. Extending a vector in $L_0$ by zero puts it in $L$. We prove that the restriction to $L_0$ costs at least ten additional ranks.

Write $f(\lambda)=R(\lambda,\lambda)$ on $L_0$ and $M=R+ff^\top$ there. The binary diagonal is linear and annihilates the radical, so $M$ is alternating and $\rk M\le\rk R$. In a basis of $L_0$, $f$ depends only on the diagonal of $H$ and on $K^\top JK$, both fixed. Each free bit affects only off-diagonal entries. Identify pair coordinates with $\bigwedge^2\F_2^{29}$. The change in a pairing under any change of the fourth moments is precisely
\[
 M(\lambda,\mu)-M_0(\lambda,\mu)=\phi(\lambda\wedge\mu), \tag{1}
\]
where $M_0$ sets the free bits to zero. Indeed each four-set receives six ordered products, one for every choice of the first pair. The unrestricted binary functional $\phi$ has $\binom{29}{4}=23{,}751$ coordinates.

Extend the binary maps linearly to $\F_4=\F_2[\omega]/(\omega^2+\omega+1)$. In particular $f$ is extended linearly, without recomputing a quadratic diagonal over the larger field. All ranks are unchanged. For $x$ in this extended space of 29 coordinates consider
\[
 D_x=\{x\wedge y:x\wedge y\in L_0\otimes\F_4\}.
\]
Its internal pairings are fixed by (1). A vector $x\wedge y$ also has fixed pairing with any admissible $y\wedge w+x\wedge u$. Only the sum needs to be admissible. In Boolean coordinates, $(\sum_i x_i X_i)^2=\sum_i x_i^2 X_i$. A common factor thus removes a degree, as in \cite[Appendix~A]{cocubic}. There one factor works across blocks.

Suppose a completion on the 46 directions had rank below 95. By Lemma~\ref{rank}, $\rk M\le 94-(2\cdot46-7)=9$, hence $\rk M\le8$ by alternation. Local pairing tests force certain vectors into the radical of $M$ on all of $L_0$. A sum of pairings involving these vectors must then vanish. In that sum all the free fourth moments cancel, leaving the value one.

\begin{lemma}\label{force}
Suppose $\rk M<10$, and $D_x$ contains a nondegenerate plane. Let $v_1,\ldots,v_4$ belong to the radical of $M$ restricted to $D_x$. If every projective coefficient vector off the fourth axis gives a combination having a nonzero pairing with some admissible vector, then $M(v_4,-)=0$.
\end{lemma}
\begin{proof}
Pass to the quotient of $L_0\otimes_{\F_2}\F_4$ by the radical of $M$. The alternating rank is even, hence at most eight. The plane survives and its nondegenerate orthogonal complement has dimension at most six. The four images there span a totally isotropic subspace, of dimension at most three since it lies in its own orthogonal complement. Thus the map from the four-dimensional coefficient space to this span has a nonzero kernel. The tests exclude every projective point of the kernel except the fourth axis, so the image of $v_4$ is zero.
\end{proof}

\sect{The certificate.}
The input consists of the tensor and a list of witnesses. Appendix~\ref{app:data} specifies the masks and coordinate conventions. The pair bits follow lexicographic order on $i<j$, and a field mask $[a,b]$ encodes $a+\omega b$. The checker reduces $K_0$ against $Q$, writing $B=K_0+QD$, so $L_0=\ker B$. On $L_0$ one has $D\lambda-JK_0\lambda\in\ker Q$. Thus $D^\top QD$ and $K_0^\top JK_0$ give the same correction there.

For each of 38 centers the verifier finds a plane with nonzero mutual pairing. It checks the orthogonality of three fixed signals and each candidate fourth signal against the whole of $D_x$ by testing membership of the corresponding functional in the row space of the admissibility equations. There are 93 such fourth signals. For each coefficient vector, normalize the first nonzero entry to one. Of the 85 projective points, 21 have fourth coordinate zero and can be checked once per center. Another 63 have fourth coordinate nonzero and at least one earlier nonzero coordinate. Each of the $38\cdot21+93\cdot63=6{,}657$ tests checks admissibility and a nonzero pairing with a partner of the form above. The only remaining point is the fourth axis. The formal proof checks the 84 off-axis points separately for every fourth signal, hence $93\cdot84=7{,}812$ checks including repeats. It only needs a plane, a mutually orthogonal family orthogonal to that plane, and the specified partners. Membership in the entire internal radical is a convenient stronger test in the independent verifier.

Assume $\rk M<10$. By Lemma~\ref{force} all 93 fourth signals pair to zero. Since the underlying completion is binary, both components in the basis $1,\omega$ do so as well. Of the $2\cdot93=186$ components the certificate uses 179 and supplies 123 pairs $(l_i,r_i)$ in $L_0$ with each $l_i$ in their span. It gives
\[
 \sum_i l_i\wedge r_i=0,\qquad
 \sum_i M_0(l_i,r_i)=1.
\]
The verifier checks all 23,751 coefficients in the first equation and finds 43 ones in the second. Equation (1) makes the same sum one for every completion, including every formal assignment of the free moments. Its summands must all vanish under the assumed rank bound, a contradiction.

\begin{proof}[Proof of Theorem~\ref{main}]
We have $\rk R\ge10$, so Lemma~\ref{rank} gives $\rho\ge 2\cdot46-7+10=95$. The 14 additional columns specified by the verifier form an identity on the missing rows after reordering. Thus even the $46+406+14=466$ feature submatrix suffices. Under a linear restriction each new squarefree quadratic reduces to a combination of old quadratic and linear features. Congruence therefore takes any original completion to a consistent restricted one, preserving the lower bound in the 59 original coordinates. Finally the supplied 95 rows reproduce all $59^3=205{,}379$ ordered entries. Their evaluation matrix gives a completion of rank at most 95. Section~1.1 transfers the lower bound to programs. Appendix~\ref{app:data} uses the list $Y_0$ for the tensor. The distinct list $Y_2$, with the phase corrections verified in Section~\ref{sec:kernel}, attains the same count with the source program's outputs and phases.
\end{proof}

The first 95-row list and the one in the replacement circuit give different completions. On $L_0$ their alternating forms both have rank ten and their difference has rank fourteen. In the 99-, 97- and two 95-row lists the corresponding ranks are $14,12,10,10$. The corresponding counts of ones among the 123 pairings are $1,1,3,3$. With the first 95-row list as reference, the kernel proof fixes the right-hand tests and shows that cancellation of every free coefficient preserves the parity of the sum.

\subsection{Why a pure image alone cannot certify the last step}
For any putative list padded to 94 rows, an affine map of each row can be written $Pz$ with $z=(1,y)$. Its output signature depends only on $S$ and length parity. Apply the same map to the known 95 rows padded to 96. The following argument bounds the unrestricted optimum of every \emph{single} pure output.

Set $A=\sum zz^\top$ and $e=(1,0,\ldots,0)$. Here $\rk A=8$, $Ae=\diag A\ne0$. In the first witness (the list encoded by Lean), take the rows with integer masks $49152,139264,712704,942080,1021568$, together with the padding row. Direct substitution puts all six lifted points in $\im A$ with sum $Ae$ (mask $1305856$ with the constant in bit zero). Purity gives $PAP^\top=0$, hence $PAe=0$. The six images sum to zero and lie in $P\im A$. This space has dimension at most four since the row space of $P$ is totally isotropic modulo $\ker A$. If equality holds, that row space equals its orthogonal complement in the quotient. It contains the class of $e$, since $z'^\top A z'=z'^\top Ae$ for every $z'$. Thus some $b$ satisfies $P^\top b=e$ modulo $\ker A$. The functional $b$ is nonzero on $P\im A$ and takes value one on all six images.

In every case the images lie in an affine space of dimension at most three. Six distinct points there cannot sum to zero. In dimension three the two omitted points would also sum to zero. Delete the repeated pair. Translating the remaining 94 rows by any one of them preserves a pure signature of even length, since all lower moments vanish. A zero row can then be deleted. Thus each pure image costs at most 93.

%% file: extensions.tex
\newpage
\section{Extensions by two coordinates}\label{sec:extensions}
Write $S+cuv$ for adding a symmetric term with one old linear form $c\ne0$ and two fresh coordinates $u,v$. All six permutations are included.

\begin{lemma}\label{transfer}
Suppose the enlarged signature restricts to the old one. In a completion $G'$ let $G$ be its principal block on the old features. Suppose $h$ new linear features pair to zero with every old linear and quadratic feature, their entire $h\times h$ Gram block is zero (including the diagonal), and their rows in $G'$ are independent. Then $\rk G'\ge\rk G+2h$. If these conditions hold in every completion, the minimum rank increases by at least $2h$. In particular,
\[
 \rho(S+cuv)\ge\rho(S)+4.
\]
\end{lemma}
\begin{proof}
This also follows from \cite[Lemma~14]{fulek} applied to the old features together with the $h$ new ones. For a direct proof, eliminate an invertible principal block of the old matrix of size equal to its rank. The $h$ rows do not change, and vanish on the eliminated positions. They still have rank $h$ with a zero principal block. Selecting $h$ dual columns exhibits a nonsingular $2h$-block. In the stated extension the rows of $u,v$ have the required zeros, and pairing with $iv,iu$ for $c_i=1$ gives the identity.
\end{proof}

For the upper bound take a list $Y$ for $S$ and mark a subset $D$ of its row indices. Repeated rows can be marked separately. Require
\[
 \sum_{i\in D} y_i y_i^\top=aa^\top+gg^\top,\qquad a+g=c.
\]
Replace each marked $y$ by $y+u$ and append
\[
 a+v,\quad g+v,\quad a+u+v,\quad g+u+v .
\]
Append $u$ if $|D|$ is odd. The old projection gains two copies each of $a,g$. The one-new-variable moments cancel by the displayed matrix identity and its diagonal. The two-new-variable moments give $c$, and all moments on just $u,v$ vanish. The length increases by $4+(|D|\bmod 2)$ before cancellations. This is a known translation \cite[Lemma~III.3]{hc}, \cite[Theorem~1]{vandaele}. Add the eight-point flat $a+\langle c,u,v\rangle$, pad an odd marked set with a zero row and translate the marked rows and the points $a,g$ of the flat by $u$.

When both $a,g$ occur, marking their two positions replaces two rows by six. Related splices and plane translations appear in \cite[Fig.~2 and Lemma~40(ii)]{maz} and \cite[Eqs.~(4.2) and (5.2)]{obozov}. The difference $c$ remains available in the appended rows. If $c$ is present, add a zero row to obtain cost at most five. For any nonempty list choose a row $a$, add two copies of $a+c$ and use one in the replacement. This costs at most six. If $|Y|=\tau(S)=\rho(S)$ and the marking is even, Lemma~\ref{transfer} makes the increase exactly four for both minima. Iteration requires such a marking at each step.

\subsection{Recovering the benchmark from 67 rows}
Keep directions $0$ through $28$ and $43$ through $45$, indexed from zero. Each of the 14 deleted linear rows vanishes on $[Q\ K_0]$. Removing them leaves the same admissible space and corrected pairings. The resulting core has $d=32$, $q=7$ and a lower bound $64-7+10=67$, attained by the supplied core list. To see why the certificate applies to every core completion, let $A$ be any list realizing such a completion. Insert zeros in the deleted coordinates. Let $R$ be the known 95-row list in 46 coordinates and let $R_0$ be the same list with the fourteen coordinates zeroed. Concatenating $A,R,R_0$ matches the full signature of $R$. On triples of old coordinates the contributions of $A$ and $R_0$ cancel. On the others only $R$ contributes. On the span $W$ of the old features, the last two lists contribute identical, cancelling pairings. Hence the rank on $W$ is exactly that of the given completion. The 32 old linear columns have independent pairings against $W$, witnessed by products in old coordinates. All the tests used for the ten extra ranks involve products of the first 29 columns only. They remain valid on $W$ after correcting by old linear columns. Even imposing perpendicularity to all 46 linear columns leaves those tests available. Relaxing to the 32 old ones cannot decrease rank. Thus the same bound holds for every core completion.

The 21 additional unordered nonzero triples in the full restriction factor into seven terms, as follows. Integers encode masks with the first coordinate least significant.

\begin{center}
\small
\begin{tabular}{@{}lll@{}}
\toprule
Fresh coordinate pairs & Factor $c$ & Available pair of rows\\
\midrule
$(29,30),(31,32),(35,36)$ & $8$ & $2025142,\ 2025150$\\
$(37,38)$ & $10$ & $1630769,\ 1630779$\\
$(39,40)$ & $237289859$ & $10076816,\ 247268115$\\
$(41,42)$ & $1572874$ & $2213428,\ 3786302$\\
$(33,34)$ & $2^{35}$ & created by $(35,36)$\\
\bottomrule
\end{tabular}
\end{center}

The row masks use the 46 positions, with the deleted entries initially zero. Read the table from top to bottom and the first line from left to right. For $(29,30),(31,32),(35,36)$, each replacement supplies the next pair $a+v,g+v$ of difference $8$. The next three lines use disjoint initial pairs. Finally use $a+v,a+u+v$ from the $(35,36)$ step for $(33,34)$, since their difference is $2^{35}$. These seven replacements give $67+7\cdot4=95$.

When only positions $33,34,35$ of the four interacting positions $33,34,35,36$ survive, the term on $33,34,35$ is an isolated triple. It can be added by replacing one old row by its seven nonzero translates in a fresh three-space. The eight-point difference gives precisely the triple, at cost six, and Lemma~\ref{transfer} with $h=3$ matches it. This type of independent triple extension has precedents \cite[Theorem~10.1]{dmt} and \cite[Sec.~3]{khor}.

In detail, let $p$ count the six complete pairs outside the last table row. Let $a$ indicate the presence of $33,34,35$ together and $b$ indicate the presence of $35,36$ together. The effective dimension is $32+2p+a(3-b)$ and both optima equal $2d+3$. Inactive singleton coordinates contribute nothing. The $2^{14}$ restrictions of this benchmark give 128 distinct signatures at the original positions, all based on the core we extracted after finding the first 95-row list. For instance, keeping $33,34,35,36$ and no other added direction gives $d=36$ and cost 75. Counting the two interactions separately would count 35 twice.

\subsection{An input criterion for the exact increment}
The next result addresses a converse. A missing pair in one list gives little information by itself. For a core attaining the elementary rank bound we can sometimes decide the increment directly from its entries. The 67-row core has ten additional ranks. Below we use it to show why the equality $\tau(S)=2d-q$ matters.

\begin{theorem}\label{tri}
Assume $S$ is concise (its flattening has full rank $d$), $\tau(S)=2d-q=m$ and $0\ne c\in\im Q$. Set $h=c^\top b$ for any solution of $Qb=c$. Then
\[
 \rho(S+cuv)=\tau(S+cuv)=
 \begin{cases}
 m+4+h & \text{if some }Qb=c\text{ satisfies } S_b|_{\ker c\times\ker c}=0,\\
 m+6 & \text{otherwise}.
 \end{cases}
\]
\end{theorem}

\begin{proof}
The bit $h$ is well defined since $c$ annihilates $\ker Q$. For a symmetric matrix $F$ with diagonal $c$, vanishing on $\ker c\times\ker c$ is equivalent to
\[
 F=cc^\top+ca^\top+ac^\top=aa^\top+(a+c)(a+c)^\top
\]
for some $a$. This is immediate in coordinates with $c$ the first basis covector, by inspecting the first row. In the first case of the theorem take $F=S_b$ and any optimal old list. The rows with $y^\top b=1$ have Gram matrix $F$ and count of parity $b^\top Qb=h$. Marking them proves the upper bound. The general upper bound six covers the other case. All conditions on $b$ are linear.

For necessity the new linear rank is $d+2$ and the new Gram rank is $q$. In any completion of rank at most $m+5$, Lemma~\ref{rank} gives residual rank at most one. Every vector of self-pairing zero is then in the radical, since a nonzero symmetric rank-one form factors as an outer product. Old admissible vectors have self-pairing zero. Indeed one optimal old list realizes residual rank zero, and the diagonal on the old domain is fixed in every completion. Also the mixed features $xu,xv$ for $x\in\ker c$ have zero mixed column and zero self-pairing. Finally $uv$ has old mixed column $c$ and hence is admissible with correction $b$. Its residual self-pairing is $h$. This already gives the lower bound $m+4+h$.

Let $F_{ij}$ be the moment on $i,j,u,v$, including $F_{ii}=c_i$. Pairing $xu$ against $yv$ now gives $F(x,y)=0$ on $\ker c\times\ker c$. Pairing $uv$ against any old admissible $\lambda$ gives
\[
 \sum_{i<j}\lambda_{ij}F_{ij}=b^\top K\lambda .
\]
Consequently the off-diagonal entries of $F+S_b$ annihilate $L$. Since $L$ is the kernel of $K$ followed by passage to the quotient by $\im Q$, its annihilator consists of rows $r^\top K$ with $Qr=0$. The diagonal of $S_{b+r}$ is $Q(b+r)=c$. Thus $F=S_{b+r}$ on all entries. If the input test fails even rank $m+5$ is impossible.
\end{proof}

\sect{A counterexample without the rank equality.}
Use the coordinates in the table and take $c=10$. Write $[j]$ for the vector of bits of mask $j$. Direct evaluation gives
\[
 Q[2]=[10],\qquad c^\top[2]=1,\qquad S([10],[16],-)=Q[12]=[15].
\]
Both $[10]$ and $[16]$ belong to $\ker c$. For every solution of $Qb=c$ we have $S_b([10],[16])=c^\top[12]=1$. Without the assumption $m=2d-q$, the test would predict six extra rows. The pair $1630769,1630779$ in fact gives a 71-row optimum, four above 67.

One can see where the extra rank went. With $D$ this pair, set
\[
 p=Y[12]+(Y[10])\odot(Y[16]),\qquad r=Y[2]+\mathbf1_D ,
\]
where $\odot$ denotes entrywise multiplication. Both vectors lie in $(\im Y)^\perp$, and their Gram matrix is $\left(\begin{smallmatrix}0&1\\1&1\end{smallmatrix}\right)$. The usual replacement sends each of the two rows to its translates by $u,v,u+v$. Let $I$ copy each selected entry three times and leave other entries unchanged. It is an isometry. In the new list $Y'$ the vector $Ir$ is $Y'[2]+(Y'u)\odot(Y'v)+Y'u+Y'v$, where $u,v$ in an evaluation denote the corresponding unit inputs. The last two terms lie in the radical of the linear column space. Thus the corrected product of the new pair uses a nondegenerate plane already present in the old residual space. The zero-residual hypothesis in Theorem~\ref{tri} rules out precisely this possibility.

\sect{A strict separation from testing one direction.}
Take the twenty rows in eleven coordinates given by
\[
 148,1231,2002,1404,799,1281,997,1721,1,2,584,4,8,16,32,64,128,256,512,1024 .
\]
They have $d=11$ and $q=2$. For $c=[473]$ one has $Q[4]=[473]$ and $c^\top[4]=0$, so $h=0$. Write $Yx$ for evaluation of a mask $x$ on this list, and multiply evaluation vectors componentwise. A short obstruction to the test in Theorem~\ref{tri} is
\[
 Y1=(Y11)(Y1425)+(Y32)(Y65).
\]
All four masks on the right are in $\ker c$ while $c^\top 1=1$, where $1$ denotes the first unit mask. Pairing this identity with $Yb$ gives a contradiction for any qualifying $b$. Hence both optima for the extended signature are 26.

Partition and two-slice bounds appear in \cite[Sec.~16.5 and Proposition~21.1]{beiers}. We compare with the following specific single-direction test. For a signature $T$ of effective dimension $d'$ and direction $z$, put $A=T_z$, $B=Q_T+A$, $r=\rk[A\ B]$. Our lower bound on $\tau(T)$ is
\[
 \rk A+\rk B+2(d'-r)+\epsilon .
\]
Work on a complement of the flattening kernel. Here $\epsilon=1$ if $d'>0$, no nonzero effective direction has slice $Q_T$, and one vector $w$ solves both $Aw=\diag A$ and $Bw=\diag B$, and is zero otherwise. To see the bound, split the rows by their value on $z$. In each part the column space of dimension $p_j$ has radical dimension $p_j-a_j$, where $a_j$ is its Gram rank. Its length is at least $2p_j-a_j$. The common kernel of the two Gram matrices embeds into the sum of the radicals, so $\sum_j(p_j-a_j)\ge d'-r$. At equality in both estimates each column space contains its orthogonal complement, hence the all-ones vector. The difference between that vector and the evaluation of $w$ lies in the radical in each part. Equality also makes the common-kernel embedding surjective. Correcting $w$ by a preimage then yields a slice equal to $Q_T$. This proves the extra unit in the stated case.

The maximum over all $2^{13}=8192$ directions is 24 for this example, even with $\epsilon$. We selected this example after finding that the direction test matched all 1,496 checks in a separate sample, including repeated draws.

\subsection{A cost-four extension with no usable pair in any optimum}
The notes in \cite{ftqc} give examples where a pair cannot be peeled from a particular solution. Here we exclude such a pair in \emph{every} shortest list, while allowing a cost-four extension. The construction accepts any core with $\rho=\tau$, including the 67-row core with residual rank ten. Let $X$ and $Z$ be independent three-spaces of row vectors and let $e$ be a seventh basis vector. Let $T$ be the signature of the fourteen points $e+x$ with $x$ running over the nonzero points of either space. This is the sum of two pure volume forms. Indeed the two missing points $e$ would cancel, and the sum over a full affine three-space contributes exactly its volume form. Remove $a=e+x_1$ and $g=e+z_1$ with $0\ne x_1\in X$, $0\ne z_1\in Z$, obtaining $B$. Put $c=a+g$.

\begin{theorem}\label{apart}
For every disjoint signature $A$ with $\rho(A)=\tau(A)=m$, the signature $A+B$ has both optima $m+12$. No shortest list for $A+B$ contains two rows differing by $c$. Nevertheless $A+B+cuv$ has both optima $m+16$.
\end{theorem}
\begin{proof}
We show that for every row $p$, including those meeting both blocks,
\[
 \rho\big(A+B+p^{\otimes3}+(p+c)^{\otimes3}\big)\ge m+12. \tag{2}
\]
Write $s=p+a$, retaining all its old coordinates, and denote the signature inside (2) by $R$. Take the six-dimensional subspace of new input directions $H=\ker c$ within the seven-space. Its linear features are orthogonal to all old features because $c$ vanishes there, and to each other because the change of the Gram matrix from $A$ is $cs^\top+sc^\top$.

A zero contraction $R_z$ would make the corresponding linear row vanish. For $z\in H$ its diagonal is $s(z)c$, forcing $s(z)=0$. In this case the four vectors $a,g,p,p+c$ all take the same value on $z$. Expanding their four squares leaves
$T_z=a(z)(cs^\top+sc^\top)$. A nonzero contraction of $T$ has rank two or four. At rank two its image lies entirely in one three-space, so it cannot equal a rank-two form with $c$ in its image. Therefore $T_z=0$. The only nonzero possibility for $z$ is the direction dual to $e$, where $a(z)=1$. This requires $s\in\{0,c\}$, precisely $p=a,g$. In either exceptional case $R=A+T$ and the six directions dual to $X,Z$ suffice instead. Lemma~\ref{transfer} proves (2).

For $A+B$ itself the same $H$ works. A vanishing contraction would give $a(z)=g(z)=0$ from its diagonal and then $T_z=0$, forcing $z=0$. Concatenating the twelve specified rows with an $m$-row optimum for $A$ attains the bound. Deleting a pair from a shortest list would give $m+10$ rows for (2), which is impossible. Finally all twelve rows together have Gram matrix $aa^\top+gg^\top$. Mark them to achieve $m+16$, and apply Lemma~\ref{transfer} once more.
\end{proof}

Disjoint copies can be attached in any order. Repeated attachments on the same factor use a pair created by the preceding step. With $k$ copies and $h_i$ subsequent extensions on copy $i$, both optima are $m+12k+4\sum_i h_i$. Each unused copy retains the obstruction by absorbing everything else into $A$. In particular the 67-row core gives $79$ and $83$ for one copy before and after extension.

%% file: fixed.tex
\section{Extension costs with prescribed fourth moments}\label{sec:fixed}
The 67-row core has residual rank ten. Its shortest lists need not agree on their fourth moments. Can fixing those moments prevent an optimal extension? Vandaele \cite[p.~24, Theorem~7 and Problem~2]{vandaele} already considers length with prescribed fourth-order data. Here we fix the old table and prescribe only the new moments through degree three. In classical flat extension one grows the degree while asking for no change of rank \cite[Theorems 1.4--1.5]{laurent}. Moment matrix methods for tensor decomposition also impose conditions beyond the rank of a formal completion \cite[Theorem~2.14 and Sec.~3]{bernardi}. Here we introduce fresh variables and measure the increase in rank for a prescribed change of the cubic.

Let the $m>0$ rows of $Y$ represent $S$ in the original coordinates, let $c\ne0$, and let the evaluation matrix $Z$ of all linear and squarefree quadratic features have row rank $m$. Fix the entire old principal matrix $G=Z^\top Z$. Define $\rho_G$ and $\tau_G$ for $S+cuv$ by minimizing completion rank and list length respectively with this old matrix prescribed. The new list may replace every old row. All moments involving the new coordinates that are free in the original problem remain free. A marking is any subset $D$ satisfying the two-square identity in Section 3, including the possibility of a zero summand.

For $H=\ker c$ let $\mathcal B$ consist of linear maps $b:H\to(\im Y)^\perp$ satisfying
\[
 b(x)\cdot\big((Yx)\odot(Yz)\big)=0 \qquad (x\in H,\ z\in\F_2^d).
 \tag{3}
\]
Here $d$ denotes the number of old coordinates. Testing basis vectors and their pairwise sums for $x$ and basis vectors for $z$ suffices by polarization. Let $P$ be the span of all values of all such maps, with alternating form
\[
 M_P(p,r)=p\cdot r+(p\cdot p)(r\cdot r).
\]

\begin{theorem}\label{fixed}
If $\rk M_P<4$ or $\dim\mathcal B\le 1$, then $\rho_G=\tau_G=m+\delta$, where $\delta$ is four if an even marking exists, five if only odd markings exist, and six otherwise.
\end{theorem}

\begin{proof}
All three constructions in Section~\ref{sec:extensions} preserve the old positive-degree moments. The parity of the length can change. Lemma~\ref{transfer} gives the lower bound $m+4$. Consider a completion of rank $m+4+j$, $j\in\{0,1\}$. Pass to its nondegenerate quotient. The linear features $u,v$ span a totally isotropic plane $U$. The space $W=U^\perp/U$ is nondegenerate of dimension $m+j$. All old features descend to $W$ and have Gram matrix $G$. Their span has dimension at least $m$. If it had dimension $m+1$, it would be all of $W$ and its Gram rank would be $m+1$, a contradiction. Hence it is a nondegenerate $m$-space. Sending each old feature to its evaluation column in $Z$ is an isometry to $\F_2^m$, since both spans are nondegenerate and the two Gram matrices agree.

For $x\in H$, the features $xu$ and $xv$ are in $U^\perp$. Project their classes in $W$ onto the old space. Each projected family satisfies (3). Indeed the product with an old linear coordinate is zero, and the moment on $uxxz$ reduces to that on $uxz$, which also vanishes. The same holds with $v$. Each class has self-pairing zero. When $j=1$ its coordinate on the orthogonal line is therefore the self-pairing of its old projection. When $j=0$ this self-pairing vanishes. Thus all pairings between these classes are given by $M_P$.

Within each family the pairings vanish since $u^2=u$ and $v^2=v$. If $\rk M_P<4$, then in the nondegenerate quotient of $P$ each family spans at most a line, since the alternating rank is at most two. Their cross pairing has rank at most one. Alternatively, if $\dim\mathcal B\le1$, one map is zero or the two maps are identical. The cross pairing then vanishes by the within-family calculation. But this pairing on $H$ is precisely $F|_{H\times H}$ for $F_{ik}$ the moment on $i,k,u,v$. It is alternating there because $\diag F=c$. Its rank must be zero.

The feature $uv$ also belongs to $U^\perp$. Its projection onto the old space is the indicator of some $D$ in evaluation coordinates. Pairing it with all old linear and quadratic features gives $\sum_D yy^\top=F$. The two-square identity follows from $F|_{H\times H}=0$ and $\diag F=c$. When $j=0$, self-pairing zero of $uv$ forces $|D|$ even. These necessities match the constructions.
\end{proof}

The test is linear in the unknowns. Once $c$ is fixed, $aa^\top+(a+c)(a+c)^\top=ac^\top+ca^\top+cc^\top$ is affine in $a$. One can replace the rank condition on $P$ by fixing to zero all fourth moments involving $v$ and three old indices. In that case every $xv$ above is orthogonal to the old space, hence is zero in $W$ because a nondegenerate line contains no nonzero isotropic vector. The constructions attain this added constraint as well.

\subsection{A two-row penalty on the 67-row core}
Let $Y_0$ be the first 95-row witness and $Y_1$ another optimal list. We chose the extra interaction by comparing row differences after projection onto the core of Section~\ref{sec:extensions}. The second unit mask $c=[2]$ occurs as a difference in the projection of $Y_1$ but is absent from that of $Y_0$. The latter fact alone does not exclude a cost-four extension, as Theorem~\ref{apart} shows. Let $G_0$ be the old matrix of the 67 rows used in that section. For these rows the system (3), including the requirement $b(x)\in(\im Y)^\perp$, has zero nullity. With 31 basis inputs for $H$ there are $31\cdot67=2077$ scalar unknowns before imposing orthogonality. The columns $(Yx)\odot(Yz)$ with $x,z\in H$ span all 67 dimensions. A marking would have to be orthogonal to all these columns, yet have nonzero first moment $c$. Thus no marking exists and Theorem~\ref{fixed} gives 73.

A different 67-row list for the same core, obtained by projecting $Y_1$, contains the pair $1630776,1630778$. Its old matrix $G_1$ differs from $G_0$ on the moment indexed by $0,1,2,5$, which changes from one to zero. Using this pair attains 71 and the transfer bound excludes 70 even without fixing the old matrix. Therefore
\[
 \rho_{G_0}=\tau_{G_0}=73,\qquad
 \rho_{G_1}=\tau_{G_1}=\rho(S+cuv)=\tau(S+cuv)=71.
\]
Both old matrices have minimum rank 67. The extra cost comes solely from retaining one particular optimal matrix. This interaction is additional to the seven attachments in the original block.

\newpage
\begin{samepage}
\begin{corollary}\label{original}
Let $\widehat G_0,\widehat G_1$ be the full matrices of $Y_0$ and $Y_1$ on the original 59 coordinates. For $k\ge1$, attach $k$ disjoint pairs of new coordinates, each with the same original factor $[1152]$. The minimum ranks and minimum lengths for this new signature agree. With $\widehat G_0$ fixed they equal $97+4k$. With $\widehat G_1$ fixed or with neither fixed they equal $95+4k$.
\end{corollary}
\end{samepage}
\begin{proof}
Restriction sends $[1152]$ to $[2]$ in the 46 chosen coordinates and sends the old matrices to the corresponding core matrices after the remaining 14 directions are discarded. Start with the first fresh pair on the core. Restore the seven original attachments in their valid order and then add the other $k-1$ pairs. Each step costs at least four by Lemma~\ref{transfer}. The two lower bounds are thus $73+28+4(k-1)$ and $71+28+4(k-1)$. For the first witness take the row 49152 and add two copies of 50304 before replacing a pair. The second has the pair $7419099280,7419100176$. Each step preserves the old positive-degree moments and supplies a reusable pair.
\end{proof}
This yields a family of extensions of the same benchmark with a two-row penalty for keeping the first optimal matrix. At $k=0$ both old matrices cost 95.

\subsection{The middle price and the other known solutions}
Among the 72 supports in our catalogue, four give a cost of 99 for the first extra pair, ten give 100 and the remaining 58 give 101. The table gives one example of each cost, using $Y_0$ and $Y_1$ from Corollary~\ref{original} and the list $Y_2$ used in the replacement circuit. Each cost is the value of \emph{both} minima with the corresponding old matrix prescribed.
\begin{center}
\small
\begin{tabular}{@{}lrrrr@{}}
\toprule
Markings & Supports & Example & Core, $c=[2]$ & Full, $c=[1152]$\\
\midrule
Even possible & 4 & $Y_1$ & 71 & 99\\
Only odd & 10 & $Y_2$ & 72 & 100\\
None & 58 & $Y_0$ & 73 & 101\\
\bottomrule
\end{tabular}
\end{center}
For verification, project each support onto the old directions and cancel repeated pairs and zeros. All 72 projections have 67 rows. Solve the marking equations on both the projected and original lists, with and without the even parity constraint. The partitions agree. On the core, $\dim\mathcal B$ is one for the ten middle cases and zero for the last 58. Theorem~\ref{fixed} supplies the lower bounds in these cases and Lemma~\ref{transfer} suffices for the first four. The same restriction and restoration used in Corollary~\ref{original} give the full lower bounds. The upper constructions preserve all old positive-degree moments. For instance, the marking on $Y_2$ has 59 rows on the core, with $a=8,g=10$, and 71 rows at full size, with $a=49152,g=50304$. Each construction leaves a reusable pair, so subsequent identical attachments cost four each.

\subsection{Failure at alternating rank four}
For a small counterexample to dropping the rank hypothesis, put $c=15$ in twelve coordinates. Let
\[
\begin{aligned}
 A&=\{1,2,4,8,16,32,64,127\}, & I&=A\cup(A+128),\\
 B&=\{1,2,4,8,256,512,1024,1807\}, & J&=B\cup(B+2048).
\end{aligned}
\]
All mask additions are binary. Take $Y=(I\cup J)\setminus\{127,1807\}$. Its 26 rows give feature rank 26. Equation (3) has nullity three, the image span has dimension twelve and $\rk M_P=4$. There is no marking, since on these rows
\[
 Y[1]=(Y[3])\odot(Y[5])+(Y[16])\odot(Y[32])+(Y[256])\odot(Y[512]).
\]
All six factors come from $H$ but $c^\top[1]=1$.

Take each point of $I\cup J$ once, setting its $u$ bit by membership in $I$ and its $v$ bit by membership in $J$. Append unmarked copies of 127 and 1807. Both $I$ and $J$ have even size, zero sum and zero Gram matrix. Their intersection consists of $1,2,4,8$, with sum $c$. The resulting 30 rows realize the extension and preserve the old matrix. The transfer bound proves optimality with that matrix fixed. Thus the marking test alone can overestimate the cost by two, even for a fixed old matrix. When the old matrix is free, toggle the 16 points of $14+\langle 12,10,128,2048\rangle$. The nine present points are $\{2,4,8\}+\{0,128,2048\}$. Each monomial of degree at most three has zero sum on this affine four-space, so $26+16-2\cdot9=24$ rows suffice for the old signature. This leaves a question. Can the marking rule fail at $\rk M_P=4$ and $\dim\mathcal B>1$ when $Y$ itself is a shortest list?

%% file: validation.tex
\section{Computational experiments}\label{sec:checks}
\sect{Independent inputs.}
We fixed a sample generator and a capped search before drawing 160 signatures. At each $n\in\{8,10,12,16\}$ we used 20 samples per group. The first group chooses $n$ triples, $\lfloor n/2\rfloor$ pairs and $\lfloor n/4\rfloor$ singletons without replacement within each size. These represent CCZ, controlled-$S$ and $T$ contributions. The second group samples $2n$ distinct nonzero binary rows. The initial lengths have different sources, so matching them is a much less demanding test in the second group.

The baseline maximizes the preceding single-direction bound over all binary directions. To account for one extra dimension, let $C$ be the column space of any $t$-row realization in effective coordinates. Then $E=C^\perp/(C\cap C^\perp)$ has dimension $t-(2d-q)$. If $d>0$ and no nonzero effective direction has slice $Q$, the all-ones vector cannot lie in $C$, as such a representation of that vector would give a nonzero slice direction. Thus the binary self-pairing functional is nonzero on $E$. Use $p=0$ for all corrected quadratic vectors with $K\lambda\in\im Q$, and also $p=1$ in this case for those of zero self-pairing. Their images lie in spaces of dimension at most $t-(2d-q)-p$. Excluding an even alternating rank cap $r$ proves $t\ge2d-q+p+r+2$.

For the refinement we used local restrictions that saturate a putative alternating rank cap. At saturation the internal radical maps to zero in the global quotient. Requiring those vectors to pair to zero with the admissible space supplies linear equations in shared fourth moments. A contradiction excludes the cap. We also tested directions over $\F_4$, where splitting a forced vector gives two binary constraints. This capped procedure tests a simpler step than the four-signal argument of Lemma~\ref{force}. The extension-field search used projective directions of support at most three and 4,096 pseudorandom draws per input. It retained at most 128 representatives per rank pair and used up to 64 additional nonbinary directions in a joint test.

\begin{center}
\small
\begin{tabular}{@{}lrrrrr@{}}
\toprule
Sample & Size & Binary gain & Any gain & Joint gain & Exact\\
\midrule
Mixed gates & 80 & 73 & 76 & 9 & 0\\
Random rows & 80 & 78 & 78 & 0 & 76\\
\bottomrule
\end{tabular}
\end{center}

Binary gain counts strict improvements over the baseline using joint binary constraints. Any gain allows the extension field as well. Joint gain counts results exceeding both the binary joint test and the tested extension-field single directions. The columns overlap. The last column counts matches to the initial construction. In one ten-coordinate mixed instance the single-direction test and the binary joint test both gave 20. Here $2d-q=17$. With $p=1$, five equations from a joint binary and extension-field test excluded rank two on the smaller space and raised the bound to 22, leaving a gap to the supplied length 37. Across the mixed group no gap closed. The separately implemented verifier checked 185 joint certificates.

\sect{Isolating the projective step.}
A second frozen sample used twelve new mixed signatures at each of eight and ten coordinates. Suppose that a local restriction has rank $r-2s$ under the cap $r$. Its internal radical has image dimension at most $s$ in the nondegenerate quotient, by the argument of Lemma~\ref{force}. For $s=1,2$ we tested subsets of $s+1$ vectors from a chosen basis of the local radical. For each $p$ we tested one cap, the largest even $r$ with $2d-q+p+r$ at most the preceding bound. Certifying every coefficient direction excludes the cap directly. Certifying all but one forces the remaining direction into the radical. For the new step the pool contains all nonzero binary directions and all nonbinary projective representatives of support at most three. The control takes the best of the preceding search, saturation in that pool and direct exclusion.

The supplement gives the generation protocol, inputs, caps and certificates. The projective search improved 21 of the 24 preceding bounds, but all 24 bounds fell short of the initial lists. In eight instances forcing added one beyond all three controls. Seven of these eight admitted an $s=2$ proof alone and one an $s=1$ proof alone. An independent checker verified 109 joint certificates and 38 direct exclusions, some on the same inputs. These tests use $s=1,2$, compared with $s=3$ on the benchmark.

After seeing these bounds, we ran an exploratory search for shorter lists on all 24 inputs. At each target length we assigned the evaluation columns of successive coordinates, with zero padding allowed. Among rows still having identical prefixes, only the number of ones at the next coordinate matters. Their parities satisfy the prescribed moments against earlier columns and pairs. We checked the resulting lists in the original coordinates. Thirteen matched the certified bounds. The remaining eleven gaps were eight of size one, two of size two and one of size three.

Four matches occurred among the eight cases where forcing added the last unit. Their identifiers and values in the supplied sample are
\begin{center}
\small
\begin{tabular}{@{}lrrrr@{}}
\toprule
Instance & Initial list & Other tests & Forced bound & New list\\
\midrule
\texttt{m08\_08} & 30 & 17 & 18 & 18\\
\texttt{m08\_09} & 28 & 17 & 18 & 18\\
\texttt{m08\_11} & 24 & 17 & 18 & 18\\
\texttt{m10\_11} & 29 & 21 & 22 & 22\\
\bottomrule
\end{tabular}
\end{center}

\sect{Exact costs for the other eleven inputs.}
A separate enumeration ruled out a list one shorter than each of the eleven new lists. Padding with zeros covers all shorter lengths. At each prefix the verifier rebuilds all group counts compatible with the moment equations. For every such choice it either descends or checks an explicit reason for pruning. For a linear combination of assigned columns, restrict the constant column and all coordinate columns to the rows on which that combination takes a specified bit. Their Gram matrix $A$ is known from the target length and moments through degree three. Suppose that the combinations of assigned columns and the constant column whose coefficient vectors annihilate $A$ span an $h$-dimensional space of restricted evaluations. These evaluations lie in the radical of the restricted column space. The space therefore has dimension at least $\rk A+h$ and its orthogonal complement has dimension at least $h$. Fewer than $\rk A+2h$ rows on that side exclude the branch.

The verifier replayed 2,024,662 branch decisions without reaching a feasible leaf. We also checked all signatures through dimension four against exhaustive enumeration of supports. The 24 optimal lengths sum to 480. The projective search reached the optimum in 11 of 12 eight-coordinate cases and 2 of 12 ten-coordinate cases. Its largest shortfall occurred on \texttt{m10\_10}, where forcing raised 21 to 22 but the exact cost is 25. Here $2d-q=13$, $p=1$ and cap six give $13+1+6+2=22$. The extra unit $p=1$ relies on the nonzero self-pairing functional on $E$ for a realizing list, so this argument bounds $\tau$. For the eleven instances that needed enumeration, the exact decomposition length $\tau$ is now known. Determining the minimum completion rank $\rho$ remains open. In particular, it may be smaller than $\tau$, as in \cite[Sec.~5]{cocubic}.

\begin{center}
\small
\begin{tabular}{@{}lr@{}}
\toprule
Outcome on the second sample & Instances out of 24\\
\midrule
Projective search improved the preceding lower bound & 21\\
Forcing alone added a unit beyond all three controls & 8\\
Projective bound attained the optimal list length & 13\\
Independent enumeration established the remaining lengths & 11\\
\midrule
Optimal length known & 24\\
\bottomrule
\end{tabular}
\end{center}

\sect{Extension checks.}
Exhaustion in dimensions one through four gave respectively 1, 3, 13 and 58 change-of-basis classes of pairs $(S,c)$ with full flattening rank and $\rho(S)=\tau(S)$. Of the 75 classes, 17 satisfy the stronger hypotheses of Theorem~\ref{tri}. On these the predicted increments $4,5,6$ occurred six, six and five times, respectively, with no mismatch. Forty larger draws gave 37 distinct row supports in the sampled coordinates. Testing every nonzero $c\in\im Q$ gave 1,496 checks, or 1,451 distinct support--direction pairs before any change of basis. In every check the predicted length agreed with a witness and the exhaustive single-direction bound. We found the separating example later.

\section{Formal verification}\label{sec:kernel}
\sect{Inputs and statements.}
The benchmark tensor has a 128-byte NPY header and $59^3$ one-byte entries. An independent decoder compares the bytes on disk to the values supplied to Lean. The formal statement of minimality quantifies over arbitrary binary matrices, including ones with zero or repeated rows. It reads ordered entries at offsets $128+3481i+59j+k$ for zero-based indices. The kernel checks the rank witnesses, the partner tests, the cancellation of the free coefficients, and the attaining list.

\sect{Relaxed problem.}
For the relaxed problem we minimize the binary row rank of a consistent table. A rank-$w$ factorization bounds the pairing rank over $\F_4$ by $w$, by scalar extension. Evaluating the features on any realizing list as in Section~\ref{sec:moment} therefore lets us apply the local obstruction regardless of list length. Lean also verifies the two minima for the 32-direction contraction.

\sect{All intermediate restrictions.}
The kernel derives each of the $2^{14}$ restrictions from the same bytes. It masks the missing directions, determines which interactions survive and proves there are 128 distinct tables. The lower bound uses a product of coordinates 33 and 34 to separate 35 when 36 is missing. The upper check uses 10,432 rows across 128 lists. For both length and rank the ambient dimension stays 46 and competitors may have nonzero columns at unused positions.

\sect{Actual instructions.}
The kernel matches the parities of the source's 151 $T$ gates among 3,736 CNOTs to the $59\times151$ original parity matrix. The replacement shares only three rows with the 95-row list of Appendix~\ref{app:data}. Its positive $T$ phases alone leave 43 linear and 437 quadratic coefficients to correct modulo eight. The 950 instructions comprise 95 forward $T$, 789 CNOT, 25 CZ, 12 $S_{\rm gate}$, 16 $S_{\rm gate}^\dagger$ and 13 $Z$ gates.

The proof of circuit optimality binds both lists of instructions to the rendered file bytes. The kernel checks the identity output maps and compares the zero-input phase, the first and second differences at zero, and the constant third differences. Summing differences along bit flips gives equality on all inputs. An independent interpreter detects the effect of removing one $Z$ correction even though the tensor stays the same.

The proofs in Lean 4.19.0 with Mathlib use only propositional extensionality, classical choice and quotient soundness. We check the general extension criteria, catalogue and sampling study separately. The formal statements use the specified bytes and the semantics of Section~1.1.

\section{Discussion}
The 950 instructions witness exact phase agreement and save two charged gates over the 97-row list. After additional search our program uses 814 CNOTs and CZs, compared with 776 in our synthesis of the 99-row reference. These counts depend on synthesis and phase corrections. The objective counts charged gates inside one block. Two consecutive copies of an identical diagonal block need no $T$ gates in this model. Each doubled parity coefficient is even. Computing the parity, applying the corresponding power of $S_{\rm gate}$ and uncomputing it requires no $T$ gates.

Lemma~\ref{transfer} carries the ten residual ranks of the core through every attachment. Theorem~\ref{apart} shows why even testing every optimal core for a suitable pair can miss an exact extension. Theorem~\ref{tri} gives an input test in a complementary regime. The split $99,100,101$ shows how the fourth moments chosen by one optimization can constrain the next. Another question concerns the lower bound. Every single pure affine image considered in Section~\ref{sec:moment} admits 93 rows or fewer. Can one certify 95 by coupling several images or imposing conditions on their common lift?

\sect{Finding the directions.}
We split the 46 effective directions into three singletons and a 43-dimensional summand, then set aside seven pairs in the latter. On the remaining 29 coordinates we sampled centers over $\F_4$ with varying support sizes, both directly and in kernels of slices of $S$. Whenever the local pairing had rank two, we looked for partners for projective directions in its radical. Binary elimination gave a contradiction using 38 centers.

\subsection{Proofs, code and circuit}\label{sec:reproduce}
The guide in the arXiv ancillary files gives a short check of the witnesses and the replacement. For the full replay, it identifies the six input files from \cite{data,wang} and explains how to verify the Lean proofs, catalogue and enumeration trees.

\paragraph{Use of generative AI.}
We used generative AI tools to develop constructions and proofs, search the literature, write code, formalize arguments in Lean and draft the paper. The authors take full responsibility for the paper. The ancillary file \texttt{NOTICES.md} describes each tool's role.

%% file: witness.tex
\section{A direct witness and the restriction map}\label{app:data}
Use hexadecimal integers, reading bit zero as coordinate zero. The following 95 rows give the witness used in the proof of Theorem~\ref{main}. For any ordered triple of bit positions, sum the products of the corresponding three bits modulo two. Compare the resulting bytes in lexicographic order with the payload of the tensor file obtained from the benchmark revision specified in \cite{data}. This checks the upper bound directly.
{\footnotesize
\begin{verbatim}
00000000000c000 000000000022000 0000000000ae000 0000000000e6000 0000000000f9680
0000000021c4c86 0000000021c8c86 000000008434281 000000008434290 000000008434291
000000008438280 0000000084d4683 0000000084d4692 0000000084d4693 0000000084d8682
00000000a3d02a8 00000000a3dc2a8 000000132376632 00000015a1ca0b8 0000001a4803014
0000001a480f014 0000001a5283c38 0000001a528fc38 0000001a7286cb4 0000001a728acb4
0000001ba37a632 0000001baa77212 0000001baa7b692 0000001be203412 0000001be20f092
0000001bebf7232 0000001bebfb6b2 0000001d21ca438 00000074e82b41c 0000007c682b09c
00000094e86741c 0000009c686709c 000000f4e81f61c 000000fc681f29c 00001048826aa8a
000010488293c0a 00001161493a8a4 0000116149c3e24 00001172687a618 000011726883098
0000117ae87a618 0000117ae883098 00002033233663a 0000203ba33a2ba 0000243323ab1b2
0000251268fb29c 0000273ba363a3a 000188126ae30d6 0001881aeaef456 0001aa126857cdc
0001aa1ae85b85c 00021879490b4ec 000219508257242 0012187949f226c 0012195082ae4c2
021024bba3a7532 0230243323ab0b2 0230a61268c6a14 023826332147ef0 0238271aea1b81e
0238561ae83ec98 0238561ae83ecd8 0238a63ba1b2cf0 0238a7126aeea1e 0238d61268cbe98
0238d61268cbed8 0253a7bba3afa32 0273a61ae8ff81c 0292a63321cbefc 02b2a7926a9bcd2
02d1253321c30fc 02f124926a932d2 0c12a4332322436 0e222512688b098 1043a6332186a34
1043a6332186b34 1253a6bba18aeb4 1253a6bba18afb4 2432259ae887518 2602a4bba32e1b6
2820a7b3239693a 2a102692683fd94 41431b794969bbc 41531b794969bbc 41639bf94990d3c
41739bf94990d3c 4540195802c8112 4550195802c8112 456098f1c96d13c 457098f1c96d13c
\end{verbatim}
}
The following 46 masks are input directions in the same coordinates. Read across each line. To restrict a row, replace it by its 46 binary dot products with these masks. Use directions 0 to 28 for the local pairing. Retain those and directions 43 to 45 for the core.
{\footnotesize
\begin{verbatim}
000008737432ca0 080000010e00c02 0000080ac410820 08013419f895e85 00020638ce7fea6
0002344ae05d026 00013c6b9a23006 0001340150004aa 00013c737a32826 00020428b87fa04
000000789232002 0000081076106e2 08013c0ab810f8e 00013479bc32c8c 00013c1172106ae
0000001bbc01200 00013478963200e 0001341aca22a2e 00013478c26eeae 0800080b2a00c82
080008192a00c82 0000083076106a2 08013c8ab810e8e 000004000000000 000010000000000
0000881076106a2 08113c0ab810e8e 00213c0ab810e8e 004000000000000 000000014810a20
000000010a00c82 000000015810a20 0000001b8a00c82 00020429e06f034 000000000000001
0000001a9210a02 000000000400000 0000000136106a2 000000016e106a2 00013c0ab810e8e
080000000000000 000000625822a22 0000081076106a2 0002065992ceeae 0003082008e2a22
00030840084100a
\end{verbatim}
}
\sect{Checking the lower bound.}
The numerical archive contains the full partner and parity data in \texttt{certificate.json}. The short check uses \path{quick/lower95.json}. The independent numerical checker builds the pairing with the free bits set to zero, verifies the premises of Lemma~\ref{force} and checks the two sums that follow it. The separate Lean bundle uses a realizing list for the reference pairing. The two checks need only agree on the parity of the final sum. The replacement program uses the 95-row witness $Y_2$ discussed in Section~\ref{sec:fixed}.

\sect{How we found the list.}
The search started from the necessary conditions for a length of 95. We looked for a set of 30 points on 14 bits whose quadratic features reproduced a candidate fourth-moment matrix. We then restored pairs of coordinates, solved linear equations for missing labels and expanded pairs of rows with prescribed differences. The last four expansions took 79 rows in 38 coordinates to 95 rows in 46 coordinates. The result was lifted back to the original 59 bits.

%% file: appendix.tex
\section{Reproducing the costs 71 and 73 on the core}
Each line below contains hexadecimal masks, one per point, with bit zero on the right. Compress old positions $0,\ldots,28,43,44,45$ into consecutive positions $0,\ldots,31$. The two lists define exactly the same signature. To check this, form the columns of each list, intersect any three columns allowing repetition, and compare population counts modulo two. The two feature matrices both have row rank 67.

{\footnotesize
\begin{verbatim}
      Old matrix G0                     |            Old matrix G1
00000006 00000008 0000e23d 000a2772    |    00000006 00000008 0000e236 000a277f
00122770 0018e231 0018e235 0018e23b    |    0012277d 0018e236 0018e238 0018e23a
001ee6b6 001ee6be 0021c634 002ca3b0    |    001ee6b3 001ee6bb 0021c63f 002ca3bd
0034a3b2 0039c63e 0048a3b8 0050a3ba    |    0034a3bf 0039c635 0048a3b5 0050a3b7
006823fc 007023fe 00822396 0099c290    |    006823f1 007023f3 0082239d 0099c29b
00a6f213 00bd0315 010a4c3d 0119a531    |    00a6f218 00bd031e 010b8f5a 01186650
0119a537 0122a352 0122a354 012564b2    |    01186656 01236032 01236034 01236038
012564b4 01368db2 013aa352 013aa354    |    0123603e 01374ed5 013ca7d9 013ca7df
04fef219 050a4c3b 05368db4 06a14f96    |    04fef212 050b8f5c 05374ed3 06a14f9d
0c9d87d1 0ca14e5e 0ca6e213 0d99431a    |    0c9d87da 0ca14e55 0ca6e218 0d994311
0d994b1a 0e81c29c 0e8587dd 0eb94e52    |    0d994b11 0e81c297 0e8587d6 0eb94e59
0ebd0313 0ec58e13 0f814316 0f814b16    |    0ebd0318 0ec58e18 0f81431d 0f814b1d
11125601 113177c6 12a5c69c 12a5d69c    |    11139566 1130b4a1 12a5c697 12a5d697
14a6afd2 15125601 153177c6 16f9025d    |    14a6afd9 15139566 1530b4a1 16f90256
16fdc696 16fdd696 1b6e9788 1b7177c0    |    16fdc69d 16fdd69d 1b6f54ef 1b70b4a7
1cc26e57 1e9dc3d8 1f6e9788 1f7177c0    |    1cc26e5c 1e9dc3d3 1f6f54ef 1f70b4a7
20000000 40000000 80000000             |    20000000 40000000 80000000
\end{verbatim}
}
To check (3) for $G_0$, take the 31 coordinate vectors other than the second as a basis of $H$. Each unknown image is a 67-bit vector. Orthogonality to all 32 columns gives 992 equations. For each $x$ among the basis vectors and their distinct pair sums, impose (3) for each of the 32 choices of $z$ in the standard basis. The resulting 16,864 equations have rank 2,077. Using only the basis vectors leaves nullity 753. For the separate product-span check use both indices in the 31-element basis, including equal indices. Their products have rank 67.